\pdfoutput=1
\documentclass[aps,prl,twocolumn,superscriptaddress,amsfont,graphicx,nofootinbib,preprintnumbers]{revtex4-2}
\usepackage{graphicx}
\usepackage{amsmath}
\usepackage{slashed}
\usepackage{color,graphicx,epsfig}
\usepackage{ifpdf}
\usepackage{bm}
\usepackage{color}
\usepackage[english]{babel}
\usepackage{graphicx}
\usepackage{amsfonts}
\usepackage{amssymb}
\usepackage{braket}
\usepackage{hyperref}
\usepackage{xspace}
\usepackage{enumerate}
\usepackage{xcolor}

\newcommand{\bfm}[1]{\mbox{\boldmath$#1$}}

\newcommand{\gsim}{\;\rlap{\lower 3.5 pt \hbox{$\mathchar \sim$}} \raise 1pt \hbox {$>$}\;}
\newcommand{\lsim}{\;\rlap{\lower 3.5 pt \hbox{$\mathchar \sim$}} \raise 1pt \hbox {$<$}\;}

\newcommand{\ii}{\mathrm{i}}

\newcommand{\E}[2]{\mathcal{E}_{#1}\!\left(#2\right)}

\begin{document}

\title{Compton Scattering in High-Energy Limit}

\author{Wan-Li Ju}
\email{wju@ualberta.ca}
\affiliation{Department of Physics, Hebei University, Baoding, 071002, China}
\affiliation{Hebei Key Laboratory of High-precision Computation
and Application of Quantum Field Theory, Baoding, 071002, China}
\affiliation{Hebei Research Center of the Basic Discipline
for Computational Physics, Baoding, 071002, China}
\affiliation{Department of Physics, University of Alberta,
Edmonton AB T6G 2E1, Canada}

\author{Alexander A. Penin}
\email[]{penin@ualberta.ca}
\affiliation{Department of Physics, University of Alberta,
Edmonton AB T6G 2E1, Canada}


\preprint{}

\begin{abstract}
We study the electron-photon Compton scattering at high energy,
and present the result for the {\it superleading power}
contribution, which qualitatively changes the asymptotic
behavior of the total cross section. It is dominated by
small-angle scattering and with the growing energy approaches a
constant value $\sigma_\infty\sim \alpha^4 r_e^2$, where
$\alpha$ is the fine structure constant and $r_e$ is the
electron charge radius. The superleading behavior can be
observed at the  electron-photon colliders and may become one
of the cleanest tests of the nonlinear effects in quantum
electrodynamics.
\end{abstract}

\maketitle

\begin{figure}[t]
\begin{center}
\begin{tabular}{cc}
\includegraphics[width=2.4cm]{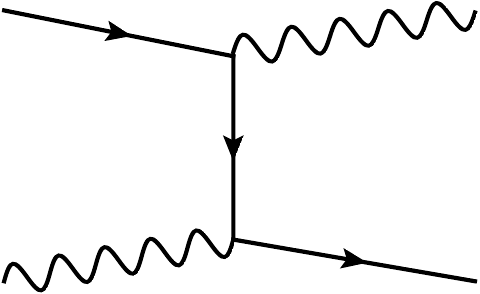}&
\hspace*{5mm}\includegraphics[width=2.5cm]{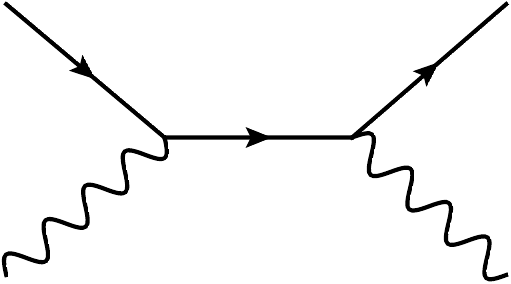}
\\[2mm]
(a)&\hspace*{5mm}(b)\\
\end{tabular}
\end{center}
\caption{\label{fig::1} Feynman diagrams for the Born amplitude of the Compton scattering}
\end{figure}

\begin{figure}[t]
\begin{center}
\begin{tabular}{ccc}
\hspace*{0mm}\raisebox{22mm}{\tiny${p_1}$}
\hspace*{19.0mm}\raisebox{22mm}{\tiny${p_3}$}
\hspace*{-27.5mm}
\raisebox{2.5mm}{\tiny${p_1}$}
\hspace*{19.0mm}\raisebox{2.5mm}{\tiny${p_3}$}
\hspace*{-23.5mm}
\raisebox{9mm}{\tiny$\ell_1$}
\hspace*{-3.5mm}
\raisebox{13.7mm}{\tiny$\ell_2$}
\hspace*{-10.0mm}
\includegraphics[width=2.6cm]{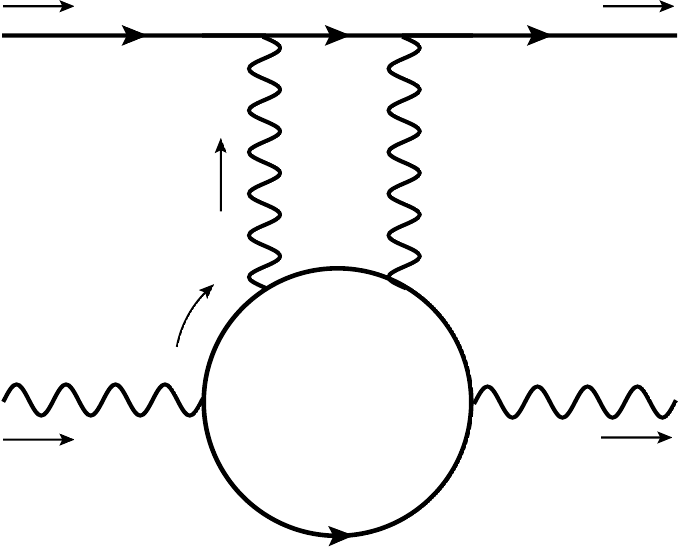}&
\hspace*{2mm}\includegraphics[width=2.6cm]{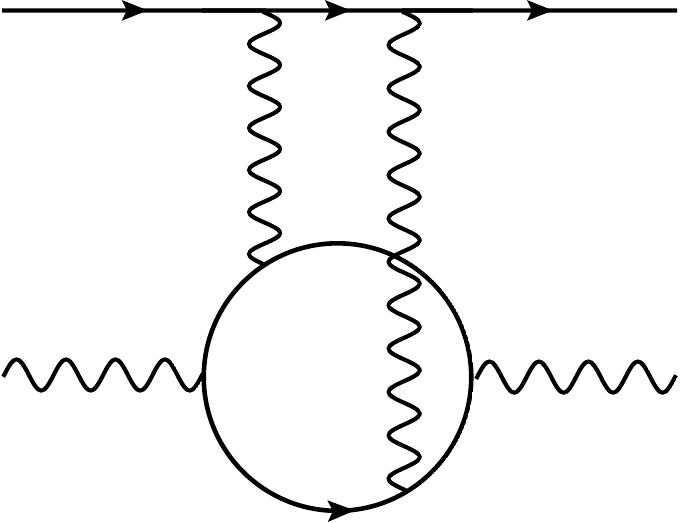}&
\hspace*{2mm}\includegraphics[width=2.6cm]{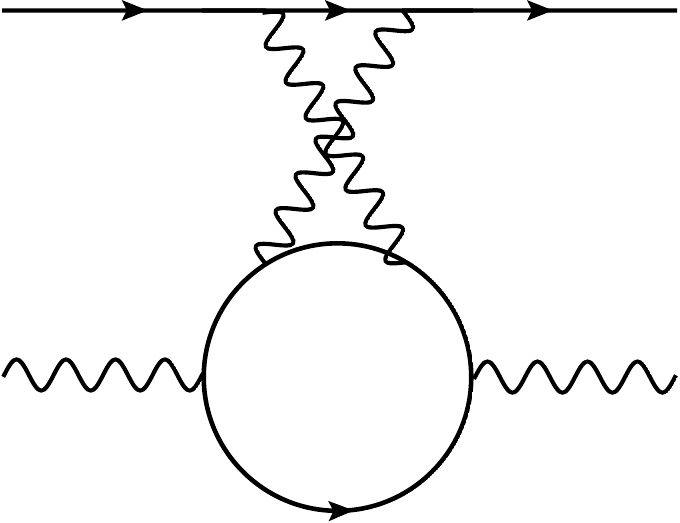}
\\[2mm]
(a)&\hspace*{2mm}(b)&\hspace*{2mm}(c)\\
\end{tabular}
\end{center}
\caption{\label{fig::2}  Feynman diagrams with the light-by-light
scattering subprocess determining the superleading power contribution.
The diagrams with the opposite direction of the closed fermion
line are not shown.}
\end{figure}

Compton scattering is one of the most fundamental processes in
quantum electrodynamics (QED). The observation of the frequency
variation of the scattered radiation \cite{Compton:1923zz}
provided an unambiguous  signal of the electromagnetic field
quantisation, and the theoretical calculation of the process
cross section
\cite{Dirac:1926wa,Gordon:1926emj,Klein:1929lcc,Tamm:1930hfd}
marked  the birth of the quantum field theory. Nowadays the
high-energy Compton scattering plays crucial role in the
collider physics
\cite{ECFADESYPhotonColliderWorkingGroup:2001ikq,
Phinney:2007gp,FCC:2018evy,Delahaye:2019omf,Barklow:2023ess} and particle
cosmology \cite{Schoenfelder:2019}. Its cross section is
measured experimentally with high precision for the photon
energy up to $11$~GeV \cite{PrimEx:2019zre,GlueX:2025hve}.
Hence, the high-precision QED  analysis of  the process is of
primary phenomenological and theoretical importance. Compton
scattering was one of the first applications of perturbative
QED \cite{Brown:1952eu}, followed over the decades by the
complete next-to-leading order (NLO) analysis
\cite{Ram:1971pi,Swartz:1997im,Denner:1998nk,Lee:2020obg,Lee:2021iid}.
Recently, the calculation of the total cross section has been
advanced to the next-to-next-to-leading order (NNLO), setting a
new benchmark in the field \cite{Li:2025bsq}. However, in the
high-energy limit the perturbative expansion in the coupling
constant is known to break down even for a weakly coupled field
theory like QED. Usually this breakdown  is associated with the
corrections enhanced by a power of large logarithm $\ln(s/m^2)$
per each power of $\alpha$,  where $\sqrt{s}$ is the total
energy of the process\footnote{In the text  $s$, $t$, and $u$
are the  Mandelstam variables} and $m$ is the electron mass. In
the high-energy limit these corrections have to be resummed to
all orders in $\alpha$ resulting in   the anomalous energy
dependence of the cross sections of the form
$(s/m^2)^{\gamma(\alpha)}$, with an anomalous dimension
$\gamma(\alpha)$ given by a series in $\alpha$. The renowned
examples of this phenomenon include the large-angle Sudakov
\cite{Sudakov:1954sw} and small-angle Regge
\cite{Cheng:1970xm,Frolov:1970ij} asymptotic behavior of the
QED amplitudes. The Compton scattering is, on the other hand,
one of a rare examples of a totaly different phenomena, when
the power low of the  cross section energy dependence changes
discontinuously at a given (sufficiently high) order of the
perturbation theory. Indeed, in the Born approximation the
process amplitude is determined by the Feynman diagrams in
Fig.~\ref{fig::1}. In the high-energy limit the cross section
is dominated, in the center of mass frame, by the  backward
scattering through the $u$-channel  electron exchange,
Fig.~\ref{fig::1}a, and decays as $\sigma_{\rm Born} \approx
2\pi\alpha^2\ln(s/m^2)/s$.  The Born result gets the
logarithmic corrections leading to the anomalous scaling of the
cross section with energy discussed above. However, starting
with the two-loop approximation, the amplitude gets a
contribution from the light-by-light scattering with the two
photon exchange in the $t$-channel, Fig.~\ref{fig::2}, which
qualitatively changes the behavior of the total cross section.
It is now dominated by the forward scattering and in the
high-energy limit approaches a constant value $\sigma_{\rm
\infty} \sim \alpha^4r_e^2$, where $r_e=\alpha/m\approx
2.8\times 10^{-15}~{\rm m}$ is the electron charge radius, with
a clear geometrical interpretation. We refer to this phenomenon
as a {\it superleading power} behavior.  It has been known
since the early days of QED
\cite{Gorshkov:1966qd,Cheng:1969eh}, but the actual
perturbative calculation of the cross section has been out of
reach so far. At the same time the recent analysis of the
high-energy Compton scattering\cite{Lee:2021iid,Li:2025bsq} is
focused on the logarithmic corrections to the Born cross
section, which do not determine the  asymptotic behavior.

In this Letter we present the calculation of the superleading
power contribution to the high-energy Compton scattering. First
we identify the relevant modes and momentum regions and, after
expanding the corresponding Feynman rules in the scale ratio
$\lambda \equiv -t/s$ with fixed $\rho\equiv -m^2/t$,   derive
the helicity amplitudes and the total cross section of the
process analitically. We then start with the full QED
expression for the two-loop amplitudes and compute them in the
limit $\lambda\to 0$,  $\rho\sim 1$ by using the modern
multiloop techniques, confirming the result of the effective
theory calculation. Finally, we  discuss  the phenomenological
impact of the superleading power effect.

Let us first discuss the physical origin of the superleading
power contribution. We consider the scattering process
$e(p_1)+\gamma(p_2)\to e(p_3)+\gamma(p_4)$, $s=(p_1+p_2)^2$
$t=(p_3-p_1)^2$,  initiated by the light-by-light scattering,
Fig~\ref{fig::2}.  In  the high-energy limit $\tau \equiv
m^2/s\ll 1$ the momenta of the colliding electron and photon in
the center-of-mass frame are well approximated by their light
cone components  $p_1\approx p^-_1\approx \sqrt{s}/2$, $p_2=
p^+_2\approx \sqrt{s}/2$, while the momentum transfer
$q=p_3-p_1\approx \bfm{q}^\perp$  has unsuppressed
components in the plane  transversal to the direction of the
collision. To get the leading  contribution to the cross
section, the virtual photon  momentum should be of order $q$,
which corresponds to the static {\it Glauber} photon modes
propagating in the transverse space. Thus, the process
saturating the cross section at high energy is represented by
the splitting of the initial state photon into collinear
electron-positron pair which scatter off the initial state
electron through the  exchange of the Glauber photons. This
elastic scattering results in the Glauber phase shift of the
electron and positron fields   so that the two-photon exchange
gives a purely imaginary amplitude  which can be interpreted
as the square of the total phase shift. Thus the superleading
power behavior is determined by the uncancelled Glauber phase.
The effect is quite similar to the nonfactorizable NNLO
contribution to the Higgs boson production through the weak
boson fusion \cite{Liu:2019tuy}, where the noncancellation of
the Glauber phase is due to the nontrivial interference of the
strong and weak interaction.

This insight  suggests a way to compute the asymptotic cross
section with the effective theory tools.  Let us sketch the
main steps of the effective theory calculation of the diagram
in Fig.~\ref{fig::2}a. Let $\ell_1$ and $\ell_2$ be the virtual
electron loop and a virtual photon momentum, respectively.
Then, the collinear and Glauber scaling implies
$\ell_1=(\ell_1^+,\ell_1^-,\bfm{\ell}_1^\perp)\sim\sqrt{s}(1,
\tau,\tau^{1/2})$ and
$\ell_2=(\ell_2^+,\ell_2^-,\bfm{\ell}_2^\perp)\sim\sqrt{s}(\tau,
\tau,\tau^{1/2})$ for $\lambda \sim \tau$. Expanding the
propagators in $\tau$ and taking into account the transversal
plane polarization of the external photons and light-cone
polarization of the Glauber photons we get an effective theory
expression for the process amplitude. The Glauber scattering
implies the on-shell fermion states. Thus the integration over
the three light-cone components $\ell_1^-$, $\ell_2^\pm$ can be
done by taking the residues of the corresponding $s$-channel
fermion propagator poles \cite{Liu:2019tuy}. The integration
domain for  the remaining light-cone component of the collinear
momentum is restricted to the interval $0<\ell_1^+<p_2^+$ to
get the propagator pole inside the integration contour (see,
{\it e.g.} \cite{Anastasiou:2020vkr}). This removes three out
of seven propagators. Then the integration over the transversal
components of the loop momenta poses no problem and can be
performed with Feynman parametrization. The remaining diagrams
are computed in the same way.  As for the light-by-light
scattering the result for the sum of the diagrams is
ultraviolet finite and does not need renormalization. Moreover,
since the leading contribution is determined by the off-shell
static photon modes, it is infrared finite. This yields the
following representation of the two independent helicity
amplitudes for the opposite and same helicities of the initial
and final photon states
\begin{eqnarray}
{\cal M_{+-}}&=&-{i\over 8}\alpha^3
{s\over m^2}\int_0^1{\rm d}\eta
\int_0^1{\rm d}\xi\,{\xi(1-\eta^2)j}
\nonumber\\
&\times &\bigg\{{4(1-\xi)\eta f}
\ln\left({g\over h}\right)
+\left[(2-3\xi)f^2\right.
\label{eq::amppm}\\
&+&\left.2(1-2\xi)(1+\eta^2)f
-\xi(1-\eta^2)^2\right]
{j\ln({j})\over {j}-1}\bigg\}\,,
\nonumber\\
{\cal M_{++}}&=&{i\over 8}\alpha^3
{s\over m^2}
\int_0^1{\rm d}\eta\int_0^1{\rm d}\xi\,
\xi[{2-\xi(1-\eta^2)]j}
\label{eq::amppp}\\
&\times &\bigg\{{4\eta f}
\ln\left({g\over h }\right)
+\left[f^2-(1-\eta^2)^2\right]
{j\ln({j})\over {j}-1}\bigg\}\,,
\nonumber
\end{eqnarray}
where $\eta=\ell_1^+/p_2$, $\xi$ is a Feynman parameter, and
\begin{eqnarray}
f(\xi)&=& {4\rho \over \xi(1-\xi)}\,, \quad
g(\eta,\xi)= 1+{(1+\eta)^2\over f(\xi)}\,,
\label{eq::aux}\\
h(\eta,\xi)&=&1+{(1-\eta)^2\over f(\xi)}\,, \quad
j(\eta,\xi)= {4\over f(\xi) g(\eta,\xi)h(\eta,\xi)}\,.
\nonumber
\end{eqnarray}

\noindent
The two-fold integrals  in
Eqs.~(\ref{eq::amppm},~\ref{eq::amppp}) can be cast into the
form of the Goncharov polylogarithms
(GPL)~\cite{Goncharov:1998kja,Goncharov:2001iea} and elliptic
multiple polylogarithms
(eMPLs)~\cite{Broedel:2017kkb,Broedel:2017siw}, the  standard
functional basis for the
modern perturbative techniques  which facilitates the
comparison with the full QED calculation.   The corresponding
expressions are given in \cite{Supp}.

The result for the  amplitudes significantly simplifies in the
kinematical limits.  For $\tau\ll\rho\ll 1$ corresponding to
the scattering angles  $\sqrt{\tau}\ll\theta\ll 1$ the helicity
amplitudes read
\begin{eqnarray}
{\cal M_{+-}}&=& i{8}
{\rho \over \tau}\alpha^3\,,\\
\label{eq::amppml}
{\cal M_{++}}&=& i\left({16\over 3}
+{16\over 9}\pi^2\right)
{\rho \over \tau}\alpha^3\,,
\label{eq::ampppl}
\end{eqnarray}
and result in  the differential cross section
\begin{equation}
{d\sigma_{\infty} \over d\cos\theta}=
\left({26\over 9} + {16\pi^2\over 27}
+{8 \pi^4\over 81}\right){\rho^2 \over \tau}
{\alpha^4\over \pi}r_e^2\,,
\label{eq::diffsigl}
\end{equation}
with $\rho\sim{\tau\over \sin^2(\theta/2)}$. For
$1\ll\rho\ll 1/\tau$, {\it i.e.} very small
scattering angles  $\tau\ll\theta\ll
\sqrt{\tau}$ the helicity amplitudes become
\begin{eqnarray}
{\cal M_{+-}}&=& i{2\over 9}{\alpha^3\over \tau}\,,
\label{eq::amppms}\\
{\cal M_{++}}&=&i\left({14\over 9}
\ln\left({\rho}\right)
+{82\over 27}\right){\alpha^3\over \tau}\,,
\label{eq::amppps}
\end{eqnarray}
and give the following differential cross section
\begin{equation}
{d\sigma_{\infty} \over d\cos\theta}=
\left({845\over 2916} + {287\over 972}\ln(\rho)
+{49\over 648}\ln^2(\rho)\right)
{\alpha^4\over \pi\tau}r_e^2\,.
\label{eq::diffsigs}
\end{equation}
In this limit the electron remains static after the scattering
in its initial rest frame. Thus up to the power corrections in
this frame  the problem reduces  to  Delbr\"uck scattering of
light in the static Coulomb field \cite{Delbruck:1933pla}. The
coefficients in Eqs.~(\ref{eq::amppms},~\ref{eq::amppps}) agree
with the corresponding limit of the  Delbr\"uck scattering
amplitudes given in \cite{Cheng:1969ab}.

For the  forward scattering $\theta\ll \tau$ the new dynamical
modes appear
\cite{Gorshkov:1966qd,Cheng:1970aiu,Delto:2025epy,Delto:2026cht}
and the above approximation cannot be used. However,  the
scattering at such  small angles is difficult to observe
experimentally and its contribution to the total cross section
is power suppressed, so we do not consider this limit here.
Finally, the total cross section reads
\begin{equation}
\sigma_{\infty} =
\kappa\alpha^4r_e^2\,,
\label{eq::totsig}
\end{equation}
where the coefficient is given by the integral
\begin{equation}
\kappa={1\over 16\pi}\,{\tau^2\over \alpha^6}
\int_0^\infty {{\rm d}\rho\over \rho^2}
\Big(|{\cal M}_{++}|^2+|{\cal M}_{+-}|^2\Big)\,.
\label{eq::kint}
\end{equation}
It can be evaluated in terms of the generalized harmonic sums
\cite{Supp} with the numerical value
\begin{equation}
\kappa=1.133593660287381\ldots\,.
\label{eq::knum}
\end{equation}
The  contribution of the diagrams with the virtual muon or
a heavier fermion running inside the loop to the cross section
is suppressed by the ratio of the electron to the heavy
fermion mass and can be neglected.

To verify the effective theory analysis we perform the full QED
calculation of the diagrams in Fig.~\ref{fig::2}. We use a
standard tool-chain. The Feynman diagrams are generated with
\texttt{FeynArts}~\cite{Hahn:2000kx} and
\texttt{FeynCalc}~\cite{Mertig:1990an,Shtabovenko:2016sxi,Shtabovenko:2023idz}
We construct ten covariant Dirac--Lorentz spin
projectors~\cite{Peraro:2020sfm} to decompose the amplitude
into ten scalar form factors.
\texttt{LiteRed}~\cite{Lee:2012cn,Lee:2013mka}  and
\texttt{Kira}~\cite{Maierhofer:2017gsa,Klappert:2020nbg,Lange:2025fba}
are used for the integration-by-parts  reduction  which  yields
$44$ planar and $53$  nonplanar master integrals (MIs). While
the result for the amplitude is ultraviolet and infrared
finite, the divergent integrals appear at the intermediate
steps and we use dimensional regularization with $d=4-2\epsilon$
throughout the
calculation. The differential equations  in the variables
$\lambda$ and $\rho$  are derived for the MIs with the help of
\texttt{Kira}. We are interested in  the high-energy limit
$\lambda \to 0$, and all $44$ planar MIs and $46$  nonplanar
MIs admit  Frobenius expansion around $\lambda = 0$, which is
performed with \texttt{Libra}~\cite{Lee:2020zfb}. Their
$\lambda \to 0$ asymptotic boundary values obey one-dimensional
differential equations in $\rho$, which are transformed into
$\epsilon$-form \cite{Henn:2013pwa} with
\texttt{CANONICA}~\cite{Meyer:2017joq} and \texttt{Libra}.
These equations are integrated in terms of GPLs by means of
\texttt{PolyLogTools}~\cite{Duhr:2019tlz}, with the   boundary
conditions at $\rho\to 0$   taken from Ref.~\cite{Lee:2024dbp}
upon analytic continuation to the physical branch
corresponding to the on-shell Compton scattering. Two of the
remaining seven nonplanar MIs are vertex integrals independent on
$\lambda$, which  can be evaluated by Feynman parameters  to
quartic eMPLs. The last five MIs at the leading power are
determined by a single  seed integral,  which is computed by
Mellin transform  as an asymptotic series in $\lambda$, and at
the leading power reduces to quartic eMPLs on the same elliptic
curve. By substituting these elliptic seeds back into the
differential equations in $\rho$ for the coefficients of the
Frobenius series in $\lambda$ we get  all five remaining MIs to
the required  orders in $\epsilon$ and $\lambda$. The final
result  for the helicity amplitude coincides with the one
obtained by integrating the effective theory expressions
Eqs.(\ref{eq::amppm},\,\ref{eq::amppp}), see  \cite{Supp}.

Let us now discuss the impact of the new contribution. As one
can see the effective expansion parameter in this case is
$\alpha$ rather than $\alpha/\pi$, which is characteristic to
the Glauber phase  and significantly increases the numerical
effect. The existing experimental study of the high-energy
Compton scattering is performed with a fixed target and the
photon energy as large as  $11$~GeV, corresponding to $s\approx
(106~{\rm MeV})^2$ \cite{PrimEx:2019zre,GlueX:2025hve}. Already
at this energy the ${\cal O}(\alpha^6)$ contribution
Eq.~(\ref{eq::totsig}) exceeds by order-of-magnitude the
$\left({\alpha\over \pi}\right)^{4}\!{\ln^8(\tau)\over
138240}\sigma_{\rm Born}$ double-logarithmic ${\cal
O}(\alpha^6)$ correction  \cite{Li:2025bsq}, suggesting a
breakdown of the logarithmic approximation.  With growing
energy the relative weight of the superleading power
contribution rapidly increases. It exceeds the  ${\cal
O}(\alpha^4)$  correction \cite{Li:2025bsq}  at about $s\approx
(17~{\rm GeV})^2$, and the leading order cross section at about
$s\approx ( 112~{\rm GeV})^2$, characteristic to the
high-energy photon collider setup
\cite{ECFADESYPhotonColliderWorkingGroup:2001ikq,Barklow:2023ess}.
However, such a high energy is not mandatory to get  a clear
experimental evidence of this light-by-light scattering
induced effect. This would require a change from the
fixed-target setup to the electron-photon collision mode when
the initial  electron and photon energies are comparable, while
the total energy of the process is of no importance  as long as
it is significantly above the electron mass. In this case the
Born differential cross section is peaked for the backward
scattering and in the forward direction approaches a constant
value \cite{Landau:VolIV} 

\begin{equation} 
{d\sigma_{\rm Born}
\over d\cos\theta}\bigg|_{\theta\to 0}
={2\pi}{\alpha^2\over
s}\,, \label{eq::diffsiglo} 
\end{equation} 
which only gives a flat background for Eq.~(\ref{eq::diffsigl})
rapidly changing with the scattering angle, ${d\sigma_{\infty}
\over d\cos\theta}\propto 1/\theta^4$. Moreover, in the
high-energy limit Eq.~(\ref{eq::diffsigl}) exceeds the Born
differential cross section for the scattering angles below the
critical value $\theta \approx  0.82^\circ$  independent on the
center-of-mass  energy and scaling parametrically  as $\theta
\sim \alpha$. At finite energies  the critical angle gets
smaller, {\it e.g.} $\theta \approx  0.53^\circ$ for
$\sqrt{s}=500$~MeV. 

To  conclude, we have derived the superleading asymptotic
behavior of the high-energy Compton scattering. It probes the
Glauber regime of the nonlinear electrodynamics, complimentary
to the experimentally observed  Delbr\"uck scattering in the
Coulomb field of heavy nuclei
\cite{Jarlskog:1973aui,Akhmadaliev:2001ik} and the
quasi-onshell light-by-light scattering  in the relativistic
heavy-ion collisions \cite{ATLAS:2019azn}. Our result completes
the QED description of the Compton scattering through the
energy scales:  from  the Thompson  classical cross section
$\sigma_{\rm Thom}= {8\pi\over 3} r_e^2$ in the soft photon
limit  to the high-energy asymptotic value $\sigma_\infty$,
Eq.~(\ref{eq::totsig}), bridged by the renowned
Klein-Nishina-Tamm formula \cite{Klein:1929lcc,Tamm:1930hfd}.
The superleading behavior can be observed in the
small-angle scattering of the moderate-energy electron-photon
collisions, and may become one of the cleanest tests of the
nonlinear effects in QED.

\begin{acknowledgments}
\emph{Acknowledgments:}
A.P. would like to thank Maximilian Delto, Tobias Huber and
Lorenzo Tancredi for numerous valuable discussions. This
research is supported in part by  NSERC. The work of A.P. is
supported in part by the Perimeter Institute for Theoretical
Physics.

\end{acknowledgments}

\onecolumngrid
\allowdisplaybreaks
\setcounter{secnumdepth}{2}

\vspace*{5mm}
\section*{Supplemental Material: Analytic Amplitudes and Cross Section}
\label{app:analytic}

The effective and the full theory calculations result in the
following expression for the helicity amplitudes in the
high-energy limit
\begin{align}
  \mathcal{M}_{+-}(\rho) &=  \ii\,\alpha^3 \frac{32\rho}{\tau}\Big[  \mathcal{N}_{+-}(\rho) + 2\rho\,\mathcal{F}_1(\rho) + 2\rho(2 - \beta)\,\mathcal{F}_0(\rho)\Big],
  \label{eq::pmpoly} \\
  \mathcal{M}_{++}(\rho) &=\ii\,\alpha^3 \frac{32\rho}{3\tau}\Big[  \mathcal{N}_{++}(\rho) + (2\rho - 1)\,\mathcal{F}_1(\rho) + \big(4\rho - (2\rho - 1)\beta\big)\,\mathcal{F}_0(\rho)\Big],
  \label{eq::pppoly}
\end{align}
where $\beta \equiv \mathrm{E}(1 - 16\rho)/\mathrm{K}(1 -
16\rho)$, with $\mathrm{K}$ and $\mathrm{E}$ being the complete
elliptic integrals of the first and second kind.  The  GPL
contribution to Eqs.~(\ref{eq::pmpoly},\,\ref{eq::pppoly}) is
given by
\begin{align}
  \mathcal{N}_{++}(\rho)  =& \frac{1}{2} + (2\rho - 1)\Big\{\ln\rho - 1 + \sqrt{1+4\rho}\Big[-3G_0 - G_0^2 + 4G_0(G_{\ii} + G_{-\ii})  - 2(G_{0,1} + G_{0,-1} + 2G_{0,\ii} + 2G_{0,-\ii})\Big]\Big\} \nonumber\\
  &  + \frac{1}{2}(6\rho - 1)G_0^2 - 2\sqrt{\rho}\Big[\frac{\pi^2}{4} + G_{0,1} - G_{0,-1} + G_0(G_{-1} - G_1)\Big],
  \label{eq:Bpp_gpl} \\
   \mathcal{N}_{+-}(\rho) = & \frac{1 - \ln\rho}{4} + \frac{1}{2}\sqrt{1+4\rho}\, G_0 + 2\rho\Big\{\ln\rho - 1 + \sqrt{1+4\rho}\Big[-3G_0 - G_0^2 + 4G_0(G_{\ii} + G_{-\ii})- 2(G_{0,1} + G_{0,-1}  \nonumber\\
  &   + 2G_{0,\ii} + 2G_{0,-\ii})\Big]\Big\}  + \rho\Big[\zeta(3) - 8(G_{0,0,1} + G_{0,0,-1} + 2G_{0,0,\ii} + 2G_{0,0,-\ii}) + 4G_0(G_{0,1} + G_{0,-1}\nonumber\\
  &   + 2G_{0,\ii} + 2G_{0,-\ii}) - 2G_0^2(G_1 + G_{-1})\Big],
  \label{eq:Bpm_gpl}
\end{align}
where
\begin{align}
  G_{c_1,\ldots,c_k}  \equiv G\!\left(c_1,\ldots,c_k;\, \frac{\sqrt{1+4\rho}-1}{2\sqrt{\rho}}\right)\,.
  \label{eq:gpl_shorthandG}
\end{align}
The eMPLs contribution reads
\begin{align}
  \mathcal{F}_0(\rho)  =  &-4\ln 2\,\E{0,1}{0,\ii} - 4\big[\E{0,1,1}{0,\ii,0} + \E{0,1,1}{0,\ii,2\ii}\big] - 2\E{0,1,1}{0,\ii,\ii} + \sum_{\sigma=\pm 1}\Big\{3\Big[\E{0,1,1}{0,\ii,\tfrac{\ii}{2}(1+\sigma\sqrt{5})}\nonumber\\
  &    + \E{0,1,1}{0,\ii,\tfrac{\ii}{2}(3+\sigma\sqrt{5})}\Big]   + \E{0,1,1}{0,0,\tfrac{\ii}{2}(1+\sigma\sqrt{5})} - \E{0,1,1}{0,0,\tfrac{\ii}{2}(3+\sigma\sqrt{5})}  - \E{0,1,1}{0,2\ii,\tfrac{\ii}{2}(1+\sigma\sqrt{5})} \nonumber\\
  & + \E{0,1,1}{0,2\ii,\tfrac{\ii}{2}(3+\sigma\sqrt{5})}\Big\},
  \label{eq:F0_e4} \\
  \mathcal{F}_1(\rho) = & 1 + 2\ln 2 + 2\big[\E{-1}{0} + \E{-1}{2\ii}\big] + \big[2 + 24\rho - 4(1 - \beta)\ln 2\big]\E{0}{0} + 2\ln 2\,\E{2}{\ii} - 2(1 - \beta)\big[2\E{0,1}{0,0} \nonumber\\
  &  + \E{0,1}{0,\ii} + 2\E{0,1}{0,2\ii}\big] + 2\big[\E{2,1}{\ii,0} + \E{2,1}{\ii,2\ii}\big] + \E{2,1}{\ii,\ii} + \sum_{\sigma=\pm 1}\Big\{-\frac{3\sigma}{2}\sqrt{1+4\rho}\Big[\E{-1}{\tfrac{\ii}{2}(1+\sigma\sqrt{5})}
  \nonumber\\
  &    + \E{-1}{\tfrac{\ii}{2}(3+\sigma\sqrt{5})}\Big]   + \big[3(1 - \beta) + 8\rho\big]\E{0,1}{0,\tfrac{\ii}{2}(1+\sigma\sqrt{5})} + \big[3(1 - \beta) - 8\rho\big]\E{0,1}{0,\tfrac{\ii}{2}(3+\sigma\sqrt{5})} \nonumber\\
  & - \frac{3}{2}\Big[\E{2,1}{\ii,\tfrac{\ii}{2}(1+\sigma\sqrt{5})} + \E{2,1}{\ii,\tfrac{\ii}{2}(3+\sigma\sqrt{5})}\Big]   - \frac{1}{2}\Big[\E{-1,1}{0,\tfrac{\ii}{2}(1+\sigma\sqrt{5})} - \E{-1,1}{0,\tfrac{\ii}{2}(3+\sigma\sqrt{5})} \nonumber\\
  &  - \E{-1,1}{2\ii,\tfrac{\ii}{2}(1+\sigma\sqrt{5})} + \E{-1,1}{2\ii,\tfrac{\ii}{2}(3+\sigma\sqrt{5})}\Big]   - \frac{1}{2}\Big[\E{2,1}{0,\tfrac{\ii}{2}(1+\sigma\sqrt{5})} - \E{2,1}{0,\tfrac{\ii}{2}(3+\sigma\sqrt{5})} \nonumber\\
  &  - \E{2,1}{2\ii,\tfrac{\ii}{2}(1+\sigma\sqrt{5})} + \E{2,1}{2\ii,\tfrac{\ii}{2}(3+\sigma\sqrt{5})}\Big]    - 2\sqrt{\rho}\Big[\E{-1,1}{\ii,\tfrac{\ii}{2}(1+\sigma\sqrt{5})} - \E{-1,1}{\ii,\tfrac{\ii}{2}(3+\sigma\sqrt{5})} \nonumber\\
  &  + \E{-1,1}{\infty,\tfrac{\ii}{2}(1+\sigma\sqrt{5})} - \E{-1,1}{\infty,\tfrac{\ii}{2}(3+\sigma\sqrt{5})}\Big]\Big\}\,,
  \label{eq:F1_e4}
\end{align}
where we introduce  the following notation
\begin{align}
  \E{n_1,\ldots,n_k}{c_1,\ldots,c_k}
  &\equiv \mathrm{E}_4\!\left(\begin{smallmatrix}n_1 & \cdots & n_k \\ c_1 & \cdots & c_k\end{smallmatrix};\, \ii + v_\rho,\, \vec{e}_\rho\right)\,,
  \label{eq:gpl_shorthand}
\end{align}
for the  standard quartic eMPLs
\cite{Broedel:2017kkb,Broedel:2017siw} with the branch points
vector
\begin{equation}
  \vec{e}_\rho = \ii + \left(v_\rho,\, -v_\rho,\, -\frac{1}{v_\rho},\, \frac{1}{v_\rho}\right)\,, \qquad v_\rho = {4\sqrt{\rho}\over 1 + \sqrt{1 - 16\rho}}\,.
\end{equation}
Eqs.~(\ref{eq::pmpoly},\,\ref{eq::pppoly}) result in 
the following representation of the coefficient $\kappa$ 
Eq.~(\ref{eq::kint})
\begin{align}
&2\pi\kappa =  \Bigl[\frac{75693915\sqrt{5}}{6422528} - \frac{1236885\sqrt{5}}{114688}\bigl(2l_c + \tfrac{1}{2}l_5\bigr)
  + \frac{575585}{131072}S_2(c^4) - \frac{13205}{12288}S_2(c^6)\Bigr]A_4
  + \Bigl(\frac{4096}{315} + \frac{247377\sqrt{5}}{17920}\Bigr)B_5 \nonumber\\
& + \Bigl[-\frac{64539733}{677376000} - \frac{2641}{7200}\zeta_2 + \frac{82459\sqrt{5}}{143360}(l_2 + l_c)\Bigr]B_4
  + \Bigl(\frac{22752449}{16515072} + \frac{2641}{1024}l_2\Bigr)A_5
  - \frac{18487}{27900}S_{1,3,2}\Bigl(\frac{1}{2},1,1\Bigr) \nonumber\\
& + \frac{277425}{4096}\bigl[S_{1,6}(c,1) - S_{1,6}(-c,1)\bigr]
  + \frac{115117}{16384}\Bigl[15\bigl(S_{4,2}(-c,c) - S_{2,4}(-c,c)\bigr) + S_{2,4}(-c,c^2) - S_{4,2}(c^2,c)\Bigr] \nonumber\\
& + \frac{1259969}{63488}\bigl(S_{1,5}(-c,c^2) - S_{5,1}(c^2,c)\bigr)
  + \frac{2316369}{507904}\bigl(S_{2,4}(c^2,c) - S_{4,2}(-c,c^2)\bigr)
  + \frac{63609157}{20316160}\bigl(S_{5,1}(c^2,1) - l_c\zeta_5\bigr) \nonumber\\
& + \frac{82459\sqrt{5}}{573440}\Bigl(96S_{1,4}\bigl(\tfrac{1}{2},c^2\bigr) + 255S_{1,4}(c^2,1) - \frac{225}{2}S_{4,1}(c^2,c^2)\Bigr)
  + \frac{832275}{262144}S_7(c^2)
  + \Bigl(\frac{8178605379}{162529280} - \frac{277425}{65536}l_c\Bigr)S_6(c^2) \nonumber\\
& - \Bigl(\frac{29804357}{2539520} - \frac{277425}{4096}l_c\Bigr)S_6(-c)
  + \Bigl[\frac{55485}{8192}(5l_c^2 - 2\zeta_2) + \frac{39615}{3968}l_c - \frac{4700163\sqrt{5}}{35840}\Bigr]S_5(c)
  + \frac{3710655\sqrt{5}}{458752}S_5(c^4) \nonumber\\
& + \Bigl[\frac{55485}{131072}(5l_c^2 - 4\zeta_2) - \frac{935390523}{20316160}l_c + \frac{88808343\sqrt{5}}{2293760}\Bigr]S_5(c^2)
  - \frac{18495}{8192}l_c(5l_c^2 - 6\zeta_2)\Bigl[S_4(c) - \frac{1}{8}S_4(c^2)\Bigr] \nonumber\\
& + \Bigl(\frac{53091423}{1015808}l_c^2 - \frac{141469689}{3174400}\zeta_2 - \frac{55485}{4096}\zeta_3\Bigr)S_4(c)
  + \frac{1471249}{253952}S_3(c)\Bigl[l_c^3 - \frac{3}{5}\zeta_2 l_c - \frac{3}{4}S_3(c) + \frac{3}{20}\zeta_3\Bigr] \nonumber\\
& + \Bigl[\frac{47025991}{2031616}l_c^2 - \frac{97673429}{12697600}\zeta_2 - \frac{13110981\sqrt{5}}{573440}l_c + \frac{277425}{32768}S_3(c)\Bigr]S_4(c^2)
  - \frac{10275}{128}\zeta_7 + \frac{119543}{3150}\zeta_2^2 l_2 - \frac{33291}{102400}\zeta_2^3 l_c \nonumber\\
& + \Bigl(\frac{92475}{16384}l_c^4 - \frac{55485}{4096}\zeta_2 l_c^2 + \frac{11097}{20480}\zeta_2^2 - \frac{247377\sqrt{5}}{179200}\zeta_2\Bigr)S_3(c)
  + \frac{99704190437}{3386880000} + \frac{97821793}{13824000}\zeta_2 - \frac{345294438557}{6773760000}\zeta_2^2 \nonumber\\
& + \zeta_3\biggl[\frac{85109381107}{4515840000} + \frac{10397921021}{457113600}\zeta_3
  + \Bigl(\frac{52389997}{12902400} - \frac{29932617\sqrt{5}}{2048000}\Bigr)\zeta_2 - \frac{28359}{25600}\zeta_2^2
  + \frac{928907131}{25395200}\zeta_2 l_c \nonumber\\
&  + \frac{11097}{8192}\zeta_2 l_c^2 - \frac{187546925}{6094848}l_c^3 - \frac{18495}{32768}l_c^4
  + \frac{25479831\sqrt{5}}{573440}l_c^2 + \frac{247377\sqrt{5}}{40960}l_2(l_2 + 2l_c) - \frac{345351}{32768}S_3(c^4) \nonumber\\
&  + \frac{550313}{327680}S_3(c^6) - \frac{742131\sqrt{5}}{57344}S_2(c^4) + \frac{247377\sqrt{5}}{81920}S_2(c^6)\biggr]
  + \Bigl(\frac{6844097\sqrt{5}}{5734400} + \frac{1847259121}{406323200}l_c + \frac{30825}{28672}l_c^2\Bigr)l_c^5 \nonumber\\
& + \Bigl(-\frac{1529678369}{103219200} + \frac{12121473\sqrt{5}}{163840} - \frac{12741}{2560}\zeta_2 - \frac{18487}{3840}l_2\Bigr)\zeta_5
  + \frac{80652999349}{7999488000}\zeta_2^3 \nonumber\\
& + \Bigl(\frac{73470969\sqrt{5}}{3584000} - \frac{880792049}{101580800}l_c + \frac{77679}{20480}l_c^2\Bigr)\zeta_2^2 l_c
  - \Bigl(\frac{2556229\sqrt{5}}{179200} + \frac{2981179081}{203161600}l_c + \frac{70281}{16384}l_c^2\Bigr)\zeta_2 l_c^3.
\end{align}
where the generalized harmonic sums are defined as follows
\begin{equation}
S_a(x) = \operatorname{Li}_a(x) = \sum_{n=1}^{\infty}\frac{x^n}{n^a},
\qquad
S_{a_1,\dots,a_d}(x_1,\dots,x_d) = \sum_{n_1 \ge \dots \ge n_d \ge 1}\prod_{j=1}^{d}\frac{x_j^{n_j}}{n_j^{a_j}},
\end{equation}
$\zeta_j = \zeta(j)$ is Riemann zeta function, $c = \frac{\sqrt{5}-1}{2}$, $l_2 = \ln 2$, $l_5 = \ln 5$, $l_c = \ln c$ and 
\begin{align}
A_4 &= 3S_4(c^2) + l_c^4 - \frac{12}{5}\zeta_2 l_c^2 + \frac{12}{125}\zeta_2^2, &
B_4 &= 24S_4\bigl(\tfrac{1}{2}\bigr) + l_2^4 - 6\zeta_2 l_2^2, \\
A_5 &= -l_c^5 + 4\zeta_2 l_c^3 - \frac{12}{25}\zeta_2^2 l_c - \frac{15}{2}S_5(c^2), &
B_5 &= S_5\bigl(\tfrac{1}{2}\bigr) - \frac{1}{120}l_2^5 + \frac{1}{12}\zeta_2 l_2^3.
\end{align}

\end{document}